\documentclass[aps,pra,reprint,amsmath,amssymb]{revtex4-2}
\usepackage{graphicx}
\usepackage{dcolumn}
\usepackage{bm}

\begin{document}

\title{Angle-resolved thermoelectric transport in EuTi$_3$Bi$_4$}

\author{
Jiahao Chen$^{1,\dagger}$, Bocheng Yu$^{2,\dagger}$, Jianjun Cao$^{1}$, Qingchen Duan$^{3}$, 
Ruidan Zhong$^{3,4}$, Tian Shang$^{2,5}$, Tian Liang$^{1,6,*}$
}
\affiliation{$^1$State Key Laboratory of Low Dimensional Quantum Physics, Department of Physics, Tsinghua University, Beijing 100084, China}
\affiliation{$^2$School of Physics, East China Normal University, Shanghai 200241, China}
\affiliation{$^3$Tsung-Dao Lee Institute, Shanghai Jiao Tong University, Shanghai 201210, China}
\affiliation{$^4$School of Physics and Astronomy, Shanghai Jiao Tong University, Shanghai 200240, China}
\affiliation{$^5$Key Laboratory of Polar Materials and Devices (MOE), East China Normal University, Shanghai 200241, China}
\affiliation{}

\affiliation{$^6$Frontier Science Center for Quantum Information, Beijing 100084, China}

\date{November 9, 2026}
\email{tliang@mail.tsinghua.edu.cn \\ $^\dagger$These authors contributed equally to this work.}
\begin{abstract}
Thermoelectric measurements provide a sensitive probe of electronic structure and carrier dynamics in quantum materials, with magnetic fields offering an effective means to reveal unconventional transport. Here, we report angle-resolved Seebeck and Nernst measurements on EuTi$_3$Bi$_4$ single crystals, which feature slightly distorted Ti kagome layers and quasi-one-dimensional Eu zigzag chains. The longitudinal Seebeck coefficient $S_{xx}$ remains positive throughout the measured temperature range and exhibits clear magnetic-field and angular dependences. The transverse Nernst signal $S_{xy}$ is strongly suppressed for in-plane fields but becomes pronounced as the field is rotated out of plane. At low temperatures, $S_{xy}$ shows a nonlinear field dependence that remains observable up to 100~K, and contains a rapidly saturating component in a phenomenological fit. A low-field nonlinearity is also present in the transverse thermoelectric conductivity $\alpha_{xy}$. Temperature--field contour maps further reveal the systematic evolution of both longitudinal and transverse thermoelectric responses. The results are consistent with an anomalous Nernst contribution, although its microscopic origin remains open.

\end{abstract}

\maketitle
\textit{Introduction.---}
Thermoelectric measurements provide an important probe of electronic transport in quantum materials. 
Unlike conventional electrical transport, which mainly reflects charge-carrier motion driven by an electric field, thermoelectric transport is driven by a temperature gradient and is therefore sensitive to the energy dependence of electronic states and scattering processes near the Fermi level~\cite{2008NM,2008Science,2017ScienceReview}. 
The longitudinal Seebeck coefficient $S_{xx}$ characterizes the voltage response along the temperature gradient, whereas the transverse Nernst signal $S_{xy}$ probes the magnetic-field-induced transverse thermoelectric response. 
Because thermoelectric coefficients contain information on carrier dynamics and the energy dependence of transport, they can reveal features that are not easily distinguished from resistivity or Hall measurements alone. 
In particular, measurements performed as functions of temperature, magnetic field, and field orientation provide a useful approach for examining anisotropic and unconventional transport responses in quantum materials.

In topological and magnetic materials, transverse thermoelectric responses are often closely connected to band geometry. 
A representative example is the anomalous Nernst effect, in which a transverse thermoelectric voltage can arise beyond the ordinary Lorentz-force contribution of mobile carriers. 
The intrinsic anomalous Nernst effect is generally associated with Berry curvature near the Fermi level and is related to the energy dependence of the anomalous Hall conductivity~\cite{QianNiu2006,RMP_AHE_Review}. 
As a result, it can be sensitive to topological band features such as band crossings, spin-orbit-coupled gaps, and Berry-curvature hot spots~\cite{AHE_CsVSb2,AHE_MnGe,ANE_cOsNs,ANE_Guan,ANE_MnSn,ANE_CsVSb,Liang2017}. 
This makes Nernst measurements a useful tool for probing Berry-curvature-related physics in systems where topology, magnetism, and multiband transport are intertwined.

Kagome materials have recently emerged as an important platform for exploring anomalous transport phenomena. 
The kagome lattice can host Dirac-like bands, flat bands, and van Hove singularities, providing a favorable electronic environment for correlation effects, spin-orbit-coupled band reconstruction, and nontrivial band geometry~\cite{Kagome1,Kagome3,ANE_CsVSb,AHE_CsVSb2,CoSnS2019,ANE_cOsNs,K4,K5,K6,K7,K8}. 
When these features are combined with magnetic order or magnetic degrees of freedom, the electronic structure may develop sizable Berry curvature and give rise to anomalous Hall and anomalous Nernst responses~\cite{AHE_MnGe,ANE_cOsNs,ANE_Guan,ANE_MnSn,GTB}. 
Consequently, kagome compounds have attracted broad interest as model systems for studying the interplay among lattice geometry, topology, magnetism, and transport. 
However, compared with electrical transport, systematic thermoelectric studies of kagome-layer materials remain relatively limited, especially angle-resolved measurements that track both longitudinal and transverse thermoelectric responses under magnetic-field rotation.

EuTi$_3$Bi$_4$ provides a suitable material platform for such an investigation. 
Its crystal structure consists of slightly distorted Ti kagome layers stacked along the crystallographic $c$ axis, together with quasi-one-dimensional Eu zigzag chains along the $a$ axis~\cite{ETB1,ETB2,ETB3,ETB4,ETB5}. 
The Ti-based kagome framework provides a structural environment in which band-geometry effects may be relevant, while the Eu sublattice introduces magnetic degrees of freedom. 
This combination suggests that the thermoelectric response of EuTi$_3$Bi$_4$ may be sensitive not only to magnetic-field strength and temperature, but also to the orientation of the magnetic field relative to the kagome layers. 
Despite this potential, the Seebeck and Nernst responses of EuTi$_3$Bi$_4$, especially their angular dependence under magnetic field, have not yet been systematically investigated.

Here we report angle-resolved Seebeck and Nernst measurements on EuTi$_3$Bi$_4$ single crystals. 
The longitudinal Seebeck coefficient $S_{xx}$ remains positive over the measured temperature range and exhibits systematic dependences on magnetic-field strength, field orientation, and temperature. 
More importantly, the transverse Nernst signal $S_{xy}$ shows a pronounced nonlinear magnetic-field dependence at low temperatures, becomes enhanced near the out-of-plane magnetic-field configuration, and remains observable up to 100~K. 
This behavior cannot be described by a simple linear ordinary Nernst response alone, but is consistent with an anomalous Nernst contribution with strong field-orientation dependence. 
To examine this interpretation, we compare the Nernst signal with the magnetization and Hall response and extract the transverse thermoelectric conductivity.

\textit{Methods.---}
EuTi$_3$Bi$_4$ single crystals were grown using a molten Bi flux method.
High-purity Eu pieces (PrMat, 99.9\%), Ti granules (Thermo Fisher Scientific, 99.99\%), and Bi granules (Aladdin, 99.999\%) were mixed in a molar ratio of 2:3:12, loaded into an alumina crucible, and sealed in an evacuated quartz ampule.
The quartz ampule was heated to 1050~$^\circ$C at a rate of 200~$^\circ$C/h.
After being held at this temperature for more than 24~h, the ampule was slowly cooled to 500~$^\circ$C at a rate of 2~$^\circ$C/h.
The excess Bi flux was removed by centrifugation, yielding single crystals with typical dimensions of 2~mm $\times$ 2~mm $\times$ 0.3~mm and a hexagonal platelet-like morphology.

Angle-resolved thermoelectric transport measurements were carried out using a homemade rotatable setup integrated into a Quantum Design Physical Property Measurement System (PPMS) rotator probe, as schematically illustrated in Fig.~\ref{fig1}(c). In this configuration, the sample was suspended between a chip-resistor heater and an oxygen-free copper cold finger, establishing a well-defined longitudinal temperature gradient $\nabla T$ along the sample while reducing parasitic heat losses. Electrical contacts were made using silver paste to ensure low contact resistance and good thermal anchoring. A DC current of 0.5--2~mA was applied to the heater to generate a stable temperature difference of $\Delta T \sim 0.5$--2~K across the sample.

The temperature difference was determined using a Type-E thermocouple by monitoring the thermoelectric voltage $V_T$, following
$\Delta T = \frac{V_T}{|S_{\rm tc}|}$,
where $S_{\rm tc}$ is the calibrated thermopower of the thermocouple. The longitudinal thermoelectric voltage $V_{xx}$ and transverse thermoelectric voltage $V_{xy}$ were recorded simultaneously using low-noise nanovoltmeters. The longitudinal Seebeck coefficient and transverse Nernst signal were calculated as

$S_{xx} = \frac{V_{xx}}{\Delta T}$,
and
$S_{xy} = \frac{V_{xy}}{\Delta T}\frac{l}{w}$,
where $l$ is the distance between the longitudinal voltage contacts and $w$ is the transverse width of the sample. To minimize mixing between longitudinal and transverse signals caused by contact misalignment, $S_{xx}$ was symmetrized and $S_{xy}$ was antisymmetrized with respect to magnetic field.The thermoelectric field sweeps plotted in the main figures span $-4$ to $+4$~T. Figure~\ref{fig1} shows the characterization of sample Q1. The electrical, magnetic, and thermoelectric data in Figs.~\ref{fig2}--~\ref{fig7} are from sample Q2. The angle-resolved measurements on Q1 are given in Supplemental Figs.~S2--S4. We also calculated $\alpha_{xx}$ and $\alpha_{xy}$ from the measured $\sigma_{xx}$, $\sigma_{xy}$, $S_{xx}$, and $S_{xy}$ using $\boldsymbol{\alpha}=\boldsymbol{\sigma}\boldsymbol{S}$.

The sample was rotated \textit{in situ} with an angular resolution better than 0.01$^\circ$. As defined in Fig.~\ref{fig1}(c), $\theta=0^\circ$ corresponds to the in-plane magnetic-field configuration, whereas $\theta=90^\circ$ corresponds to the out-of-plane configuration. All thermoelectric measurements were performed under high vacuum ($<10^{-5}$~Torr). 

\textit{Results and discussion.---}
We first establish the structural and experimental basis for the thermoelectric measurements. As shown in Fig.~\ref{fig1}(a), EuTi$_3$Bi$_4$ consists of slightly distorted Ti kagome layers, with four kagome layers stacked along the crystallographic $c$ axis within one unit cell. Eu atoms form quasi-one-dimensional zigzag chains along the $a$ axis, while the Bi sublattice separates and connects the Ti-based kagome framework. This structural arrangement provides a natural setting for anisotropic transport, in which the response can depend strongly on the orientation of the magnetic field relative to the Ti kagome layers. The sharp and regularly arranged Laue diffraction spots in Fig.~\ref{fig1}(b) confirm the single-crystalline nature and well-defined orientation of the EuTi$_3$Bi$_4$-Q1 sample.

The thermoelectric measurement geometry and field-rotation configuration are summarized in Fig.~\ref{fig1}(c). Here, $\theta=0^\circ$ and $\theta=90^\circ$ correspond to the in-plane and out-of-plane magnetic-field configurations, respectively. This angle definition is used throughout the following angle-resolved Seebeck and Nernst measurements. As a baseline thermoelectric property, the zero-field Seebeck coefficient $S_{xx}$ remains positive over the measured temperature range and increases monotonically with temperature, reaching approximately $7.3~\mu$V/K near room temperature [Fig.~\ref{fig1}(d)]. 

Figure~\ref{fig2}(a) shows the magnetic transition in sample Q2 at $T_{\mathrm m}\sim10.9$~K. On cooling through this temperature, $M/H$ rises sharply, accompanied by a change in the slope of the zero-field resistivity. At 2 and 5~K, the magnetization increases rapidly at low fields and approaches saturation at higher fields. At 50 and 75~K, it increases gradually throughout the measured field range [Fig.~\ref{fig2}(b)]. Figures~\ref{fig2}(c) and \ref{fig2}(d) show the longitudinal conductivity $\sigma_{xx}$ and Hall conductivity $\sigma_{xy}$ for the same out-of-plane field configuration. These electrical transport data are used below to calculate the thermoelectric conductivities. The corresponding resistivities are shown in Supplemental Fig.~S1.

Figure~\ref{fig3} presents the magnetic-field dependence of the longitudinal Seebeck coefficient $S_{xx}$ measured at selected temperatures and magnetic-field orientations.
At 5 and 10~K, a sharp peak near zero field is resolved at several field orientations. At 50 and 75~K, the out-of-plane $S_{xx}$ decreases rapidly with increasing field magnitude near zero field, followed by a more gradual variation at higher fields. For $\theta=90^\circ$, the magnitude of $S_{xx}$ increases substantially on warming from 5 to 200~K [Fig.~\ref{fig3}(h)].

The central result of this work is the transverse thermoelectric signal $S_{xy}$ shown in Fig.~\ref{fig4}.
It is strongly suppressed in the in-plane field configuration, whereas a pronounced transverse response develops as the field is rotated toward the out-of-plane direction.
At 5 and 10~K, the out-of-plane signal is small in magnitude but strongly nonlinear in field, with a rapid variation near zero field and a broad maximum at positive fields [Figs.~\ref{fig4}(a) and \ref{fig4}(b)]. Figure~\ref{fig4}(h) compares the out-of-plane curves at different temperatures. On warming, the magnitude of $S_{xy}$ at 4~T increases, while the strongly nonlinear low-temperature profile gradually evolves toward a more nearly linear field dependence at 200~K. In sample Q1, the out-of-plane $S_{xy}$ at 300~K is nearly linear over the measured field range [Supplemental Fig.~S3(f)].

The temperature--magnetic-field contour maps in Fig.~\ref{fig5} provide a global view of the thermoelectric response at $\theta=90^\circ$, corresponding to the out-of-plane magnetic-field configuration.
Over the measured range of 5--200~K, $S_{xx}$ increases primarily with temperature. At intermediate and high temperatures, $S_{xy}$ also increases with positive magnetic field, reaching its largest measured value at 200~K and 4~T.

At a fixed field of 4~T, $S_{xy}$ varies approximately as $\sin\theta$, reaching a maximum near $\theta=90^\circ$ and approaching zero as the field approaches the sample plane [Fig.~\ref{fig6}(a)]. This angular dependence is consistent with a transverse thermoelectric response sensitive to the out-of-plane field component. The expanded scale in Fig.~\ref{fig6}(b) resolves the same angular trend at 5 and 10~K, despite the much smaller signal.

To examine the transverse thermoelectric response further, we calculate the thermoelectric conductivities from the measured electrical conductivities and thermopower coefficients. Figures~\ref{fig6}(c) and \ref{fig6}(d) show $\alpha_{xx}$ and $\alpha_{xy}$, respectively, at 5, 10, 50, and 75~K for $\theta=90^\circ$. The low-field variation of $\alpha_{xy}$ is nonlinear at all four temperatures. Its magnitude is small at 5 and 10~K and increases substantially on warming. At 4~T, $\alpha_{xy}$ rises from $0.017~\mathrm{A\,m^{-1}\,K^{-1}}$ at 5~K to $0.29~\mathrm{A\,m^{-1}\,K^{-1}}$ at 75~K. Thus, the low-field nonlinearity persists after the longitudinal thermopower and Hall conductivity are included in the tensor conversion.

To quantify the nonlinear field dependence of $S_{xy}$ at $\theta=90^\circ$, we fit the data to the empirical expression~\cite{Liang2017,WangPRB103_045203}
\begin{equation}
S_{xy}(B)
=
S_{xy}^{\mathrm N}\frac{\mu B}{1+(\mu B)^2}
+
S_{xy}^{\mathrm A}\tanh\!\left(\frac{B}{B_0}\right),
\label{eq:nernst_fit}
\end{equation}
where $B=\mu_0H$. The coefficient $S_{xy}^{\mathrm N}$ sets the amplitude scale of the Drude-like term, and $\mu$ is its effective mobility parameter. The second term describes a saturating response with amplitude $S_{xy}^{\mathrm A}$ and characteristic field $B_0$. Figures~\ref{fig7}(a)--\ref{fig7}(e) show the measured curves, the total fits, and the individual components. This decomposition separates a broad Drude-like contribution from a saturating component that varies rapidly at low fields. The extracted $S_{xy}^{\mathrm A}$ increases from approximately $0.006~\mu\mathrm{V/K}$ at 5~K to $0.13~\mu\mathrm{V/K}$ at 50~K and $0.26~\mu\mathrm{V/K}$ at 100~K. The extracted saturating components are compared in Fig.~\ref{fig7}(f).

The relation between the anomalous Hall effect and the anomalous Nernst effect provides a framework for interpreting this component. In the intrinsic mechanism, Berry curvature imparts an anomalous transverse velocity to charge carriers, giving rise to an anomalous Hall conductivity~\cite{QianNiu2006,RMP_AHE_Review,PNAS2021}
\begin{equation}
\sigma_{xy}^{\mathrm A}
=
\frac{e^2}{\hbar}
\sum_n
\int_{\mathrm{BZ}}
\frac{d^3k}{(2\pi)^3}\,
\Omega_{n,z}(\mathbf{k})f_{n\mathbf{k}},
\label{eq:intrinsic_ahc}
\end{equation}
where $\Omega_{n,z}(\mathbf{k})$ is the out-of-plane Berry curvature of band $n$ and $f_{n\mathbf{k}}$ is the Fermi--Dirac distribution. The anomalous Nernst effect is its thermoelectric counterpart. The intrinsic transverse thermoelectric conductivity can be written as~\cite{QianNiu2006,PNAS2021}
\begin{equation}
\alpha_{xy}^{\mathrm A}
=
\frac{e^2}{\hbar}
\sum_n
\int_{\mathrm{BZ}}
\frac{d^3k}{(2\pi)^3}\,
\Omega_{n,z}(\mathbf{k})
w(E_{n\mathbf{k}}-E_{\mathrm F}),
\label{eq:intrinsic_anc}
\end{equation}
where $w$ is a thermal weighting function concentrated near the Fermi level. Hence, $\sigma_{xy}^{\mathrm A}$ reflects the Berry curvature of occupied states, whereas $\alpha_{xy}^{\mathrm A}$ probes the thermally active states near $E_{\mathrm F}$. In the low-temperature limit, the two are connected by the Mott relation,
\begin{equation}
\frac{\alpha_{xy}^{\mathrm A}}{T}
=
-\frac{\pi^2 k_{\mathrm B}^2}{3e}
\left.
\frac{\partial \sigma_{xy}^{\mathrm A}(\varepsilon)}
{\partial \varepsilon}
\right|_{\varepsilon=E_{\mathrm F}},
\label{eq:anomalous_mott}
\end{equation}
where $e>0$ is the elementary charge. The anomalous thermoelectric response is therefore sensitive to the energy dependence of the anomalous Hall conductivity near $E_{\mathrm F}$.

To examine the relation of the extracted saturating component to magnetization, we compare the field profiles and temperature evolution of the magnetic and transverse transport responses. At 2 and 5~K, the magnetization rises sharply within a narrow low-field interval and then approaches saturation [Fig.~\ref{fig2}(b)], whereas $\sigma_{xy}$ continues to evolve over a much broader field range [Fig.~\ref{fig2}(d)]. At 50 and 75~K, the magnetization is nearly linear in field, but $S_{xy}$ at the same temperatures retains a rapid low-field variation followed by a much weaker field dependence [Fig.~\ref{fig4}(h)]. Moreover, although the magnetization is large at low temperatures, $S_{xy}$ and its extracted saturating component are small at 5 and 10~K and increase substantially on warming. These differences show that the field and temperature dependences of the transverse thermoelectric response cannot be described by a simple proportionality to the bulk magnetization.

Taken together, the nonlinear Hall conductivity, the rapid low-field variation of $S_{xy}$, and the persistence of this feature in $\alpha_{xy}$ support an anomalous contribution to the transverse transport. The empirical decomposition further resolves a saturating Nernst component with a well-defined amplitude and characteristic field, whose field profile and temperature evolution differ markedly from those of the bulk magnetization. These observations can be understood consistently within the framework of Berry-curvature-related intrinsic anomalous transport. We therefore identify the extracted $S_{xy}^{\mathrm A}$ as an anomalous Nernst contribution and regard Berry curvature as its most likely microscopic origin.

\textit{Conclusion.---}
In summary, we have performed angle-resolved Seebeck and Nernst measurements on EuTi$_3$Bi$_4$ single crystals. The longitudinal Seebeck coefficient $S_{xx}$ remains positive over the measured temperature range and exhibits systematic dependences on magnetic-field strength, field orientation, and temperature, revealing an anisotropic longitudinal magneto-thermoelectric response. More importantly, the transverse thermoelectric signal $S_{xy}$ shows a pronounced nonlinear Nernst response at low temperatures, which is strongly suppressed for in-plane fields but becomes prominent as the magnetic field is rotated toward the out-of-plane direction. The low-field nonlinearity persists in $\alpha_{xy}$ at all four temperatures for which both electrical and thermoelectric data are available. An empirical decomposition of $S_{xy}$ resolves a saturating component whose field and temperature dependences differ markedly from those of the bulk magnetization. Together with the nonlinear Hall response, these results support an anomalous Nernst contribution with Berry curvature as its most likely microscopic origin. Our findings establish EuTi$_3$Bi$_4$ as a platform for exploring anisotropic anomalous thermoelectric transport in Ti-based kagome materials.

T.L. and R.Z. acknowledge the support for the project by the National Key R$\&$D Program of China (No. 2021YFA1401600). The work was also supported by the Ministry of Science and Technology of China under 2022YFA1402702, National Natural Science Foundation of China with Grants No. 12334008, and No. 12374148.

\section*{AUTHOR DECLARATIONS}

\subsection*{Conflict of Interest}
The authors declare no competing interests.

\subsection*{Author Contributions}
T.L. supervised the experiments and coordinated collaborations among the research groups. J.H.C. performed the measurements. J.H.C. and T.L. analyzed the data and wrote the manuscript with input from all authors. B.Y. and T.S. provided EuTi$_3$Bi$_4$ single crystals. J.J.C. performed Laue pattern fitting. B.Y., Q.D., R.Z.,T.S. and J.J.C. conducted Laue diffraction experiments. All authors discussed the results and commented on the manuscript.

\section*{DATA AVAILABILITY}
The data that support the findings of this study are available from the corresponding author upon reasonable request.

%

\clearpage
\onecolumngrid

\setcounter{figure}{0}
\renewcommand{\thefigure}{\arabic{figure}}

\begin{figure}[p]
  \centering
  \includegraphics[width=1\linewidth]{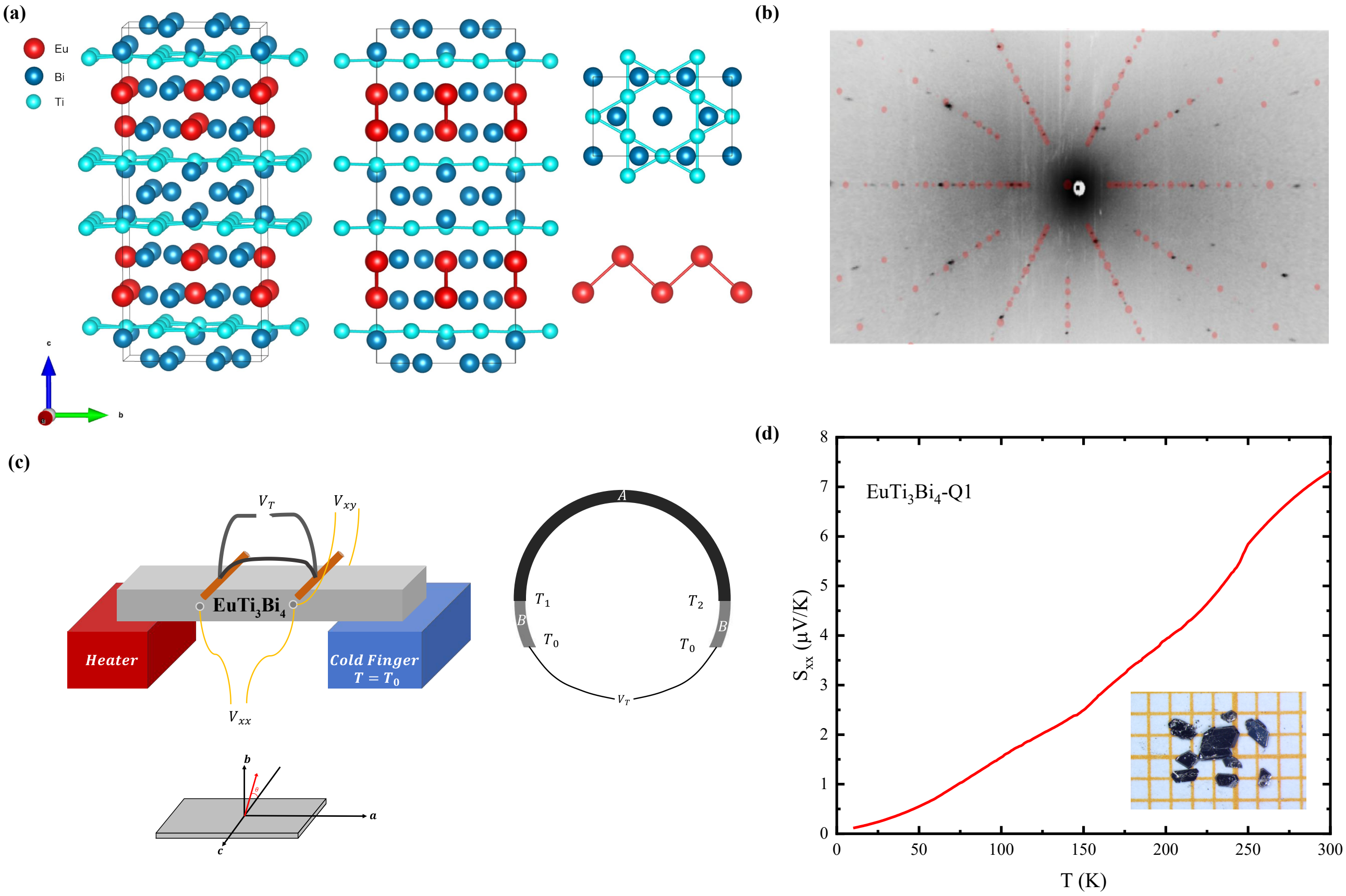}
  \caption{\textbf{Crystal structure, sample characterization, and thermoelectric transport measurement configuration of EuTi$_3$Bi$_4$-Q1.}
  (a) Crystal structure of EuTi$_3$Bi$_4$ viewed along different crystallographic directions. Eu, Bi, and Ti atoms are represented by red, blue, and cyan spheres, respectively. The structure consists of slightly distorted Ti kagome layers, with four kagome layers stacked along the crystallographic $c$ axis within one unit cell. Eu atoms form quasi-one-dimensional zigzag chains along the $a$ axis, while the Bi sublattice separates and connects the Ti-based kagome framework.
  (b) X-ray Laue diffraction pattern of a EuTi$_3$Bi$_4$-Q1 single crystal. The sharp and regularly arranged diffraction spots indicate good crystallinity and a well-defined single-crystalline orientation.
  (c) Schematic illustration of the thermoelectric transport measurement geometry. The sample is mounted between a heater and a cold finger to establish a longitudinal temperature gradient. The longitudinal thermoelectric voltage $V_{xx}$ and transverse thermoelectric voltage $V_{xy}$ are measured simultaneously, while the temperature difference across the sample is monitored through the thermoelectric voltage $V_T$ of a Type-E thermocouple. In the Type-E thermocouple schematic, A and B denote Chromel and Constantan, respectively. The lower schematic defines the rotation angle $\theta$ between the magnetic field and the sample plane; all angle-resolved thermoelectric measurements in the following figures follow this convention, where $\theta=0^\circ$ and $\theta=90^\circ$ correspond to the in-plane and out-of-plane magnetic-field configurations, respectively.
  (d) Temperature dependence of the longitudinal Seebeck coefficient $S_{xx}$ of EuTi$_3$Bi$_4$-Q1. $S_{xx}$ remains positive over the entire measured temperature range and increases monotonically with temperature, reaching approximately $7.3\mu$V/K near room temperature. The inset shows an optical photograph of representative single-crystal pieces used for transport measurements; each grid square corresponds to $1~\mathrm{mm}\times1~\mathrm{mm}$.}
  \label{fig1}
\end{figure}

\begin{figure}[p]
  \centering
  \includegraphics[width=1\linewidth]{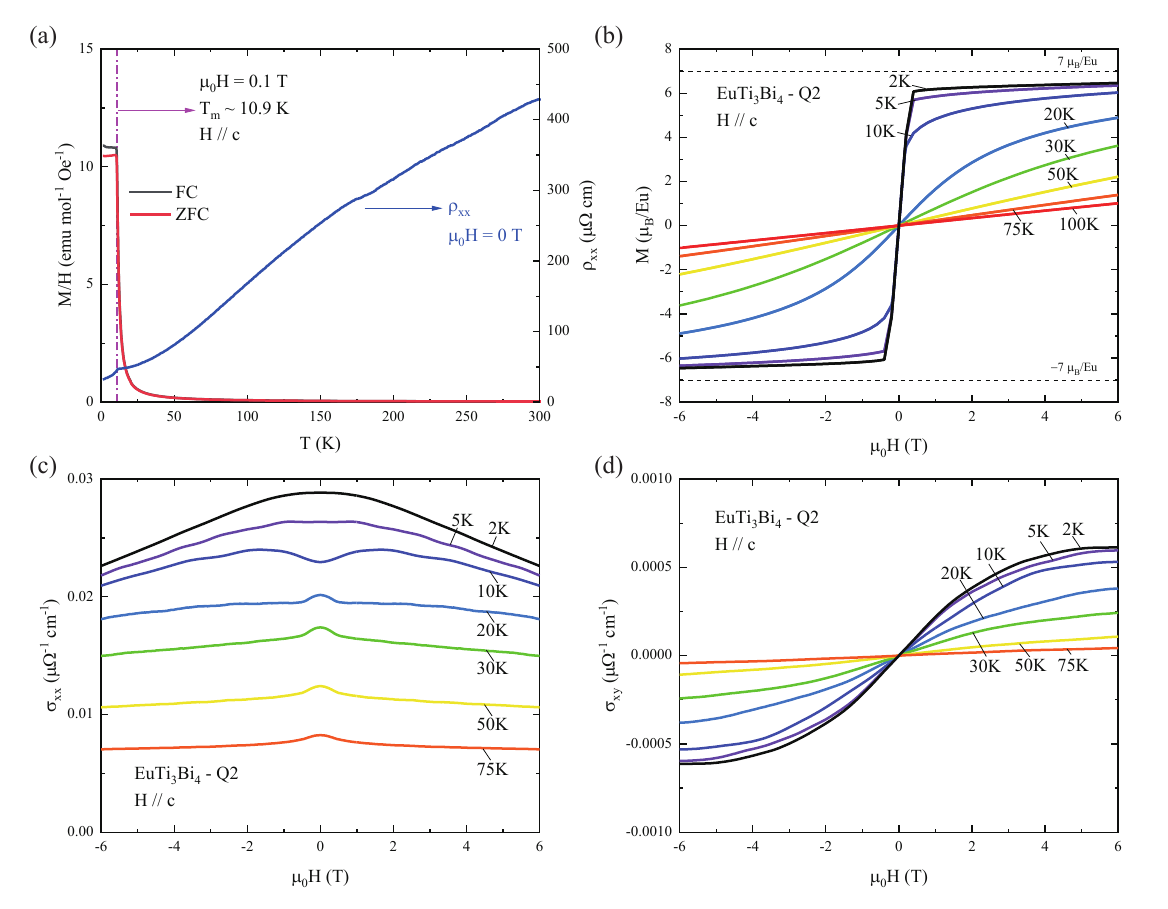}
  \caption{\textbf{Magnetic characterization and electrical transport of EuTi$_3$Bi$_4$-Q2.}
  (a) Temperature dependence of the magnetic susceptibility $M/H$ measured under field-cooled (FC) and zero-field-cooled (ZFC) conditions at $\mu_0H=0.1$~T with $H\parallel c$ (left axis), together with the zero-field longitudinal resistivity $\rho_{xx}$ (right axis). The resistivity shows metallic behavior and a change in slope near the magnetic transition at $T_{\mathrm{m}}\sim10.9$~K, marked by the vertical dashed line.
  (b) Magnetization $M$ as a function of field at the indicated temperatures for $H\parallel c$. At low temperatures, $M$ rises steeply at low fields. The horizontal dashed lines mark $\pm7\,\mu_{\mathrm B}$ per Eu ion.
  (c,d) Field dependence of the longitudinal conductivity $\sigma_{xx}$ and Hall conductivity $\sigma_{xy}$, respectively, at selected temperatures for $H\parallel c$.}
  \label{fig2}
\end{figure}

\begin{figure}[p]
  \centering
  \includegraphics[width=1\linewidth]{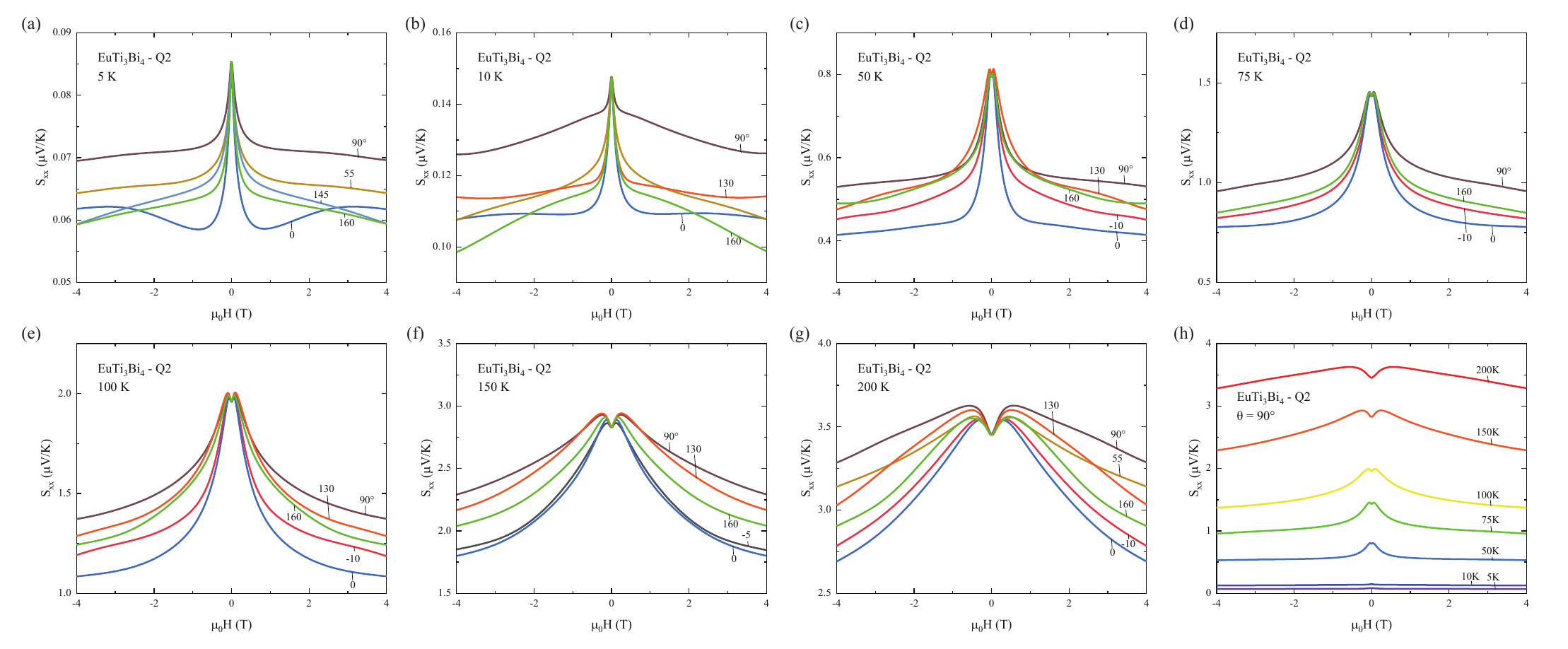}
  \caption{\textbf{Magnetic-field and angular dependence of the longitudinal Seebeck coefficient $S_{xx}$ in EuTi$_3$Bi$_4$-Q2.}
  (a--g) Field dependence of $S_{xx}$ at 5, 10, 50, 75, 100, 150, and 200~K, respectively. The rotation angle $\theta$ is indicated beside each curve. At low temperatures, $S_{xx}$ exhibits a sharp feature near zero field, and the magnitude of the field-induced change depends on the field orientation. The overall magnitude of $S_{xx}$ increases with temperature.
  (h) Comparison of $S_{xx}(H)$ at the seven temperatures for the out-of-plane field orientation, $\theta=90^\circ$. The angle is defined in Fig.~\ref{fig1}(c).}
  \label{fig3}
\end{figure}

\begin{figure}[p]
  \centering
  \includegraphics[width=1\linewidth]{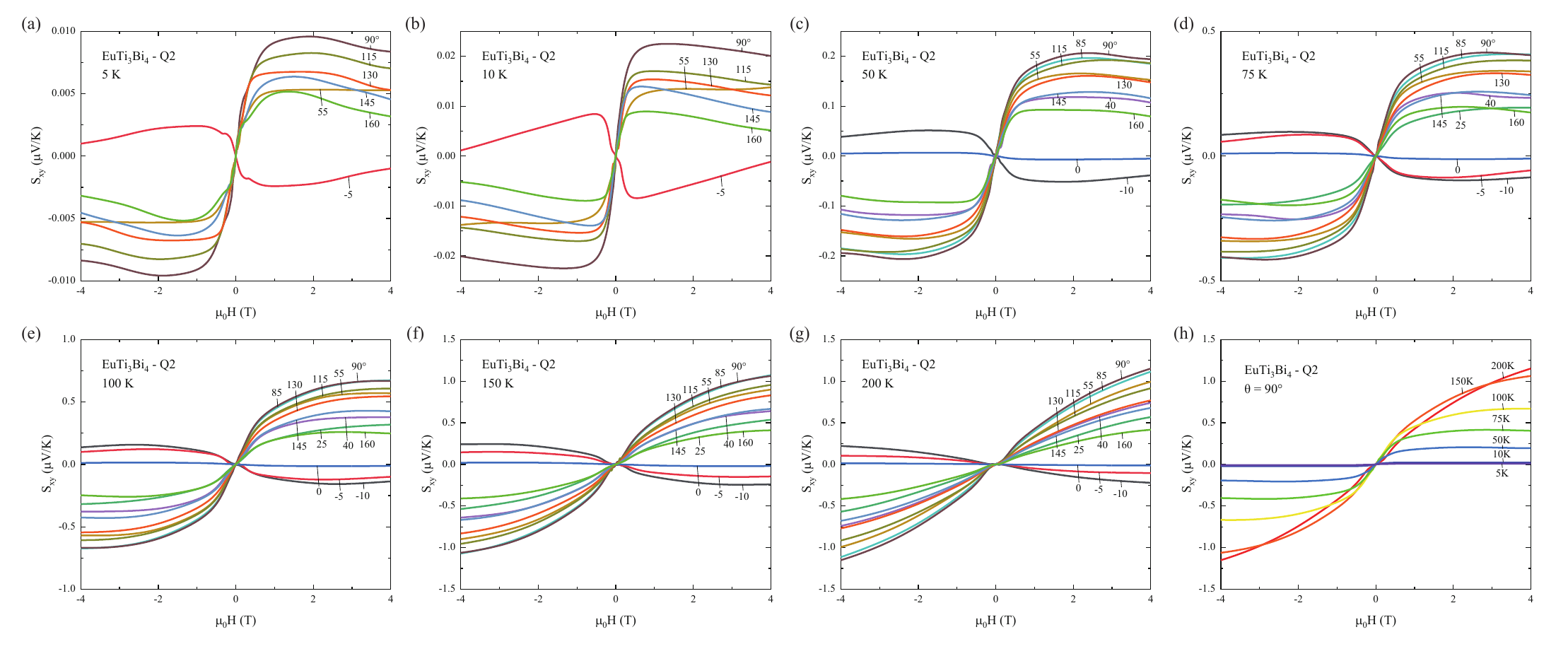}
  \caption{\textbf{Magnetic-field and angular dependence of the transverse thermoelectric signal $S_{xy}$ in EuTi$_3$Bi$_4$-Q2.}
  (a--g) Field dependence of $S_{xy}$ at 5, 10, 50, 75, 100, 150, and 200~K, respectively. The rotation angle $\theta$ is indicated beside each curve. The transverse signal is small for fields near the sample plane and increases as the field is rotated toward the out-of-plane direction.
  (h) Comparison of $S_{xy}(H)$ at the seven temperatures for $\theta=90^\circ$. The low-temperature curves vary rapidly near zero field. From 50 to 100~K, $S_{xy}$ rises steeply at low positive fields and varies more weakly at higher fields. At 150 and 200~K, $S_{xy}$ continues to increase up to 4~T. The angle is defined in Fig.~\ref{fig1}(c).}
  \label{fig4}
\end{figure}

\begin{figure}[p]
  \centering
  \includegraphics[width=1\linewidth]{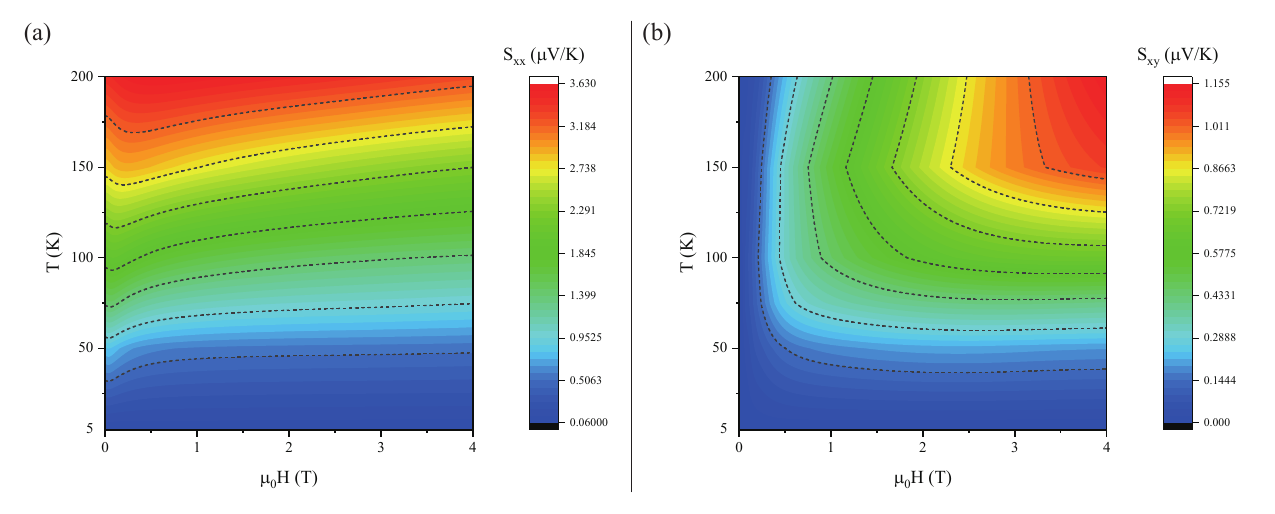}
  \caption{\textbf{Temperature--field maps of the thermoelectric response in EuTi$_3$Bi$_4$-Q2 for an out-of-plane magnetic field ($\theta=90^\circ$).}
  (a) The longitudinal Seebeck coefficient $S_{xx}$ increases primarily with temperature.
  (b) The transverse thermoelectric signal $S_{xy}$ increases with field at intermediate and high temperatures and reaches its largest measured value at 200~K and 4~T. Dashed lines in (a) and (b) are contours of constant $S_{xx}$ and $S_{xy}$, respectively.}
  \label{fig5}
\end{figure}

\begin{figure}[p]
  \centering
  \includegraphics[width=1\linewidth]{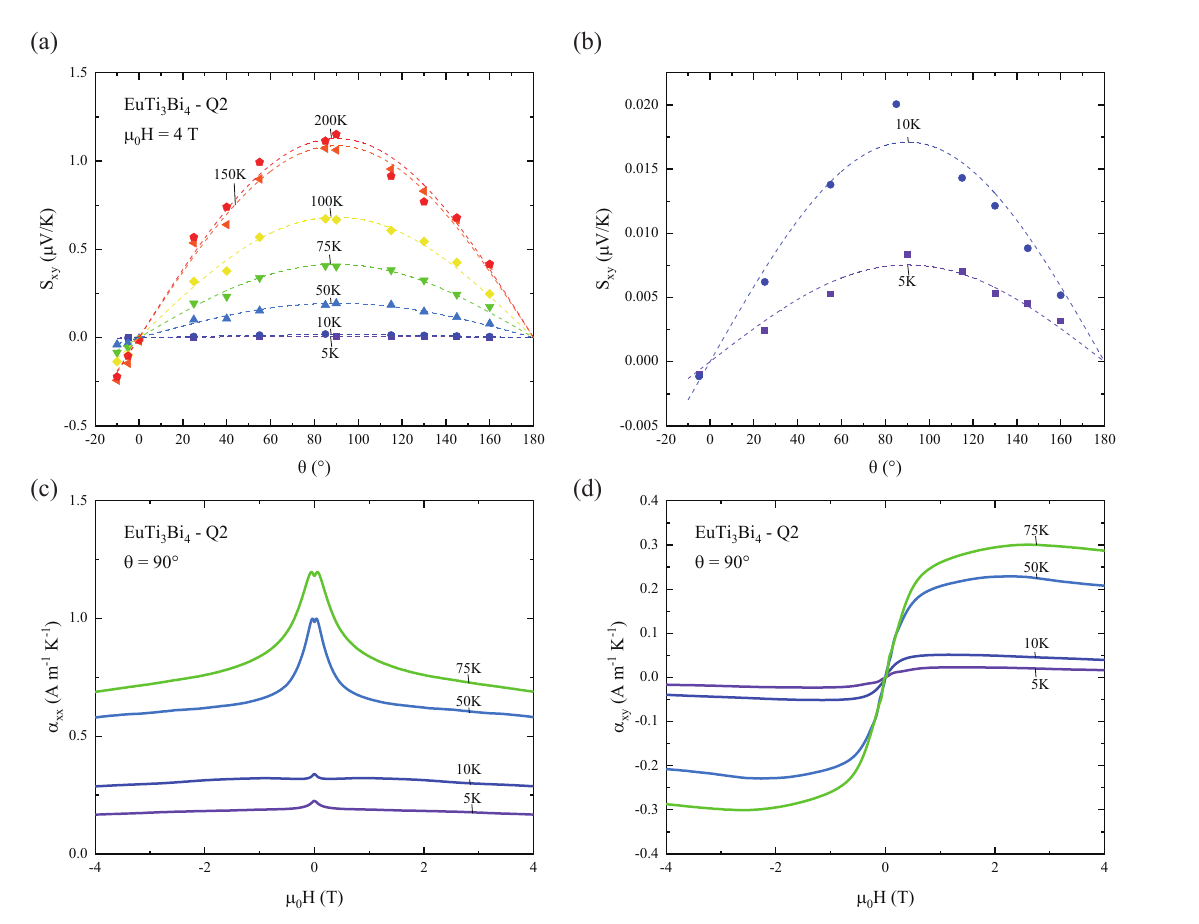}
  \caption{\textbf{Angular dependence of the transverse thermoelectric signal and field dependence of the thermoelectric conductivities in EuTi$_3$Bi$_4$-Q2.}
  (a) $S_{xy}$ as a function of $\theta$ at $\mu_0H=4$~T for the indicated temperatures. Symbols denote the measured data, and dashed curves are sinusoidal fits. The signal is largest near the out-of-plane orientation and decreases as the field approaches the sample plane.
  (b) The 5 and 10~K data and corresponding fits from (a), shown on an expanded vertical scale.
  (c,d) Longitudinal and transverse thermoelectric conductivities, $\alpha_{xx}$ and $\alpha_{xy}$, respectively, calculated from the measured electrical conductivities and thermopower coefficients at 5, 10, 50, and 75~K for $\theta=90^\circ$. The transverse conductivity $\alpha_{xy}$ shows a nonlinear field dependence near zero field at all four temperatures. Its magnitude is small at 5 and 10~K and increases substantially at 50 and 75~K.}
  \label{fig6}
\end{figure}

\begin{figure}[p]
  \centering
  \includegraphics[width=1\linewidth]{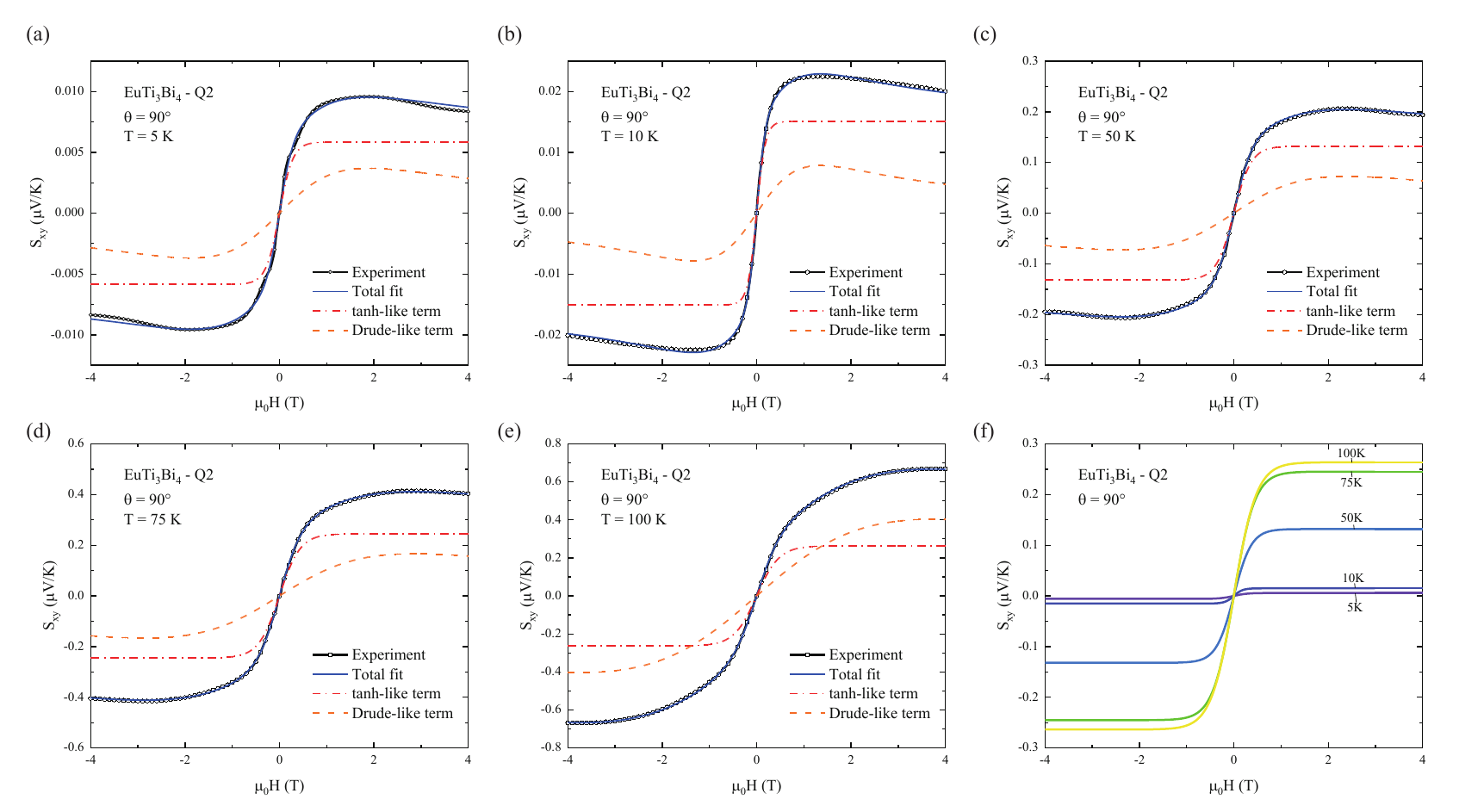}
  \caption{\textbf{Phenomenological decomposition of the transverse thermoelectric signal in EuTi$_3$Bi$_4$-Q2.}
  (a--e) Field dependence of $S_{xy}$ at 5, 10, 50, 75, and 100~K, respectively, for $\theta=90^\circ$. Open symbols denote the measured data. The blue solid line is the total fit, given by the sum of a tanh-like term (red dash-dotted line) and a Drude-like term (orange dashed line). The tanh-like term describes the rapid variation near zero field, while the Drude-like term varies more gradually with field.
  (f) Field dependence of the tanh-like term extracted at each of the five temperatures.}
  \label{fig7}
\end{figure}

\clearpage
\twocolumngrid
\onecolumngrid
\setcounter{page}{1}
\thispagestyle{empty}
\setcounter{section}{0}
\setcounter{secnumdepth}{3}
\setcounter{equation}{0}
\setcounter{table}{0}
\renewcommand{\theequation}{S\arabic{equation}}
\renewcommand{\thetable}{S\arabic{table}}

{\large\bfseries\centering
Supplemental Material for
``Angle-resolved thermoelectric transport in EuTi$_3$Bi$_4$''\par}
\vspace{8.5pt}

\setcounter{figure}{0}
\renewcommand{\thefigure}{S\arabic{figure}}

\section{Additional electrical transport data for sample Q2}

\begin{figure}[htbp]
  \centering
  \includegraphics[width=\linewidth]{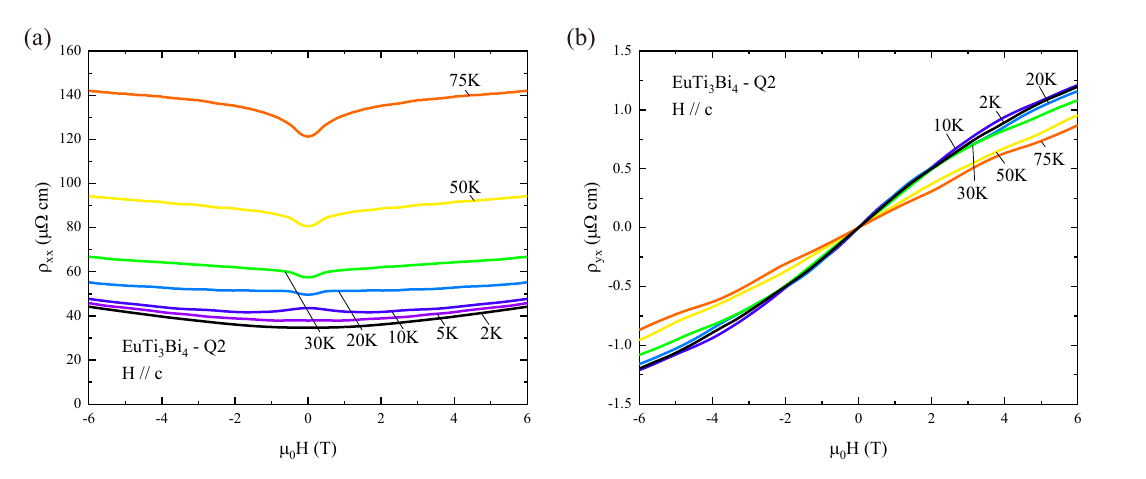}
  \caption{\textbf{Magnetic-field-dependent electrical transport of
  EuTi$_3$Bi$_4$-Q2.}
  (a) Longitudinal resistivity $\rho_{xx}$ measured at temperatures
  from 2 to 75~K with the magnetic field along the crystallographic
  $c$ axis. 
  (b) Hall resistivity $\rho_{yx}$ measured on the same sample at the
  indicated temperatures and in the same field configuration.}
  \label{fig:S1}
\end{figure}

Figure~\ref{fig:S1} presents the longitudinal and Hall resistivities
of the EuTi$_3$Bi$_4$-Q2 crystal. The magnetic field was applied along
the crystallographic $c$ axis.

\clearpage

\section{Additional thermoelectric transport data for sample Q1}

\begin{figure}[htbp]
  \centering
  \includegraphics[width=\linewidth]{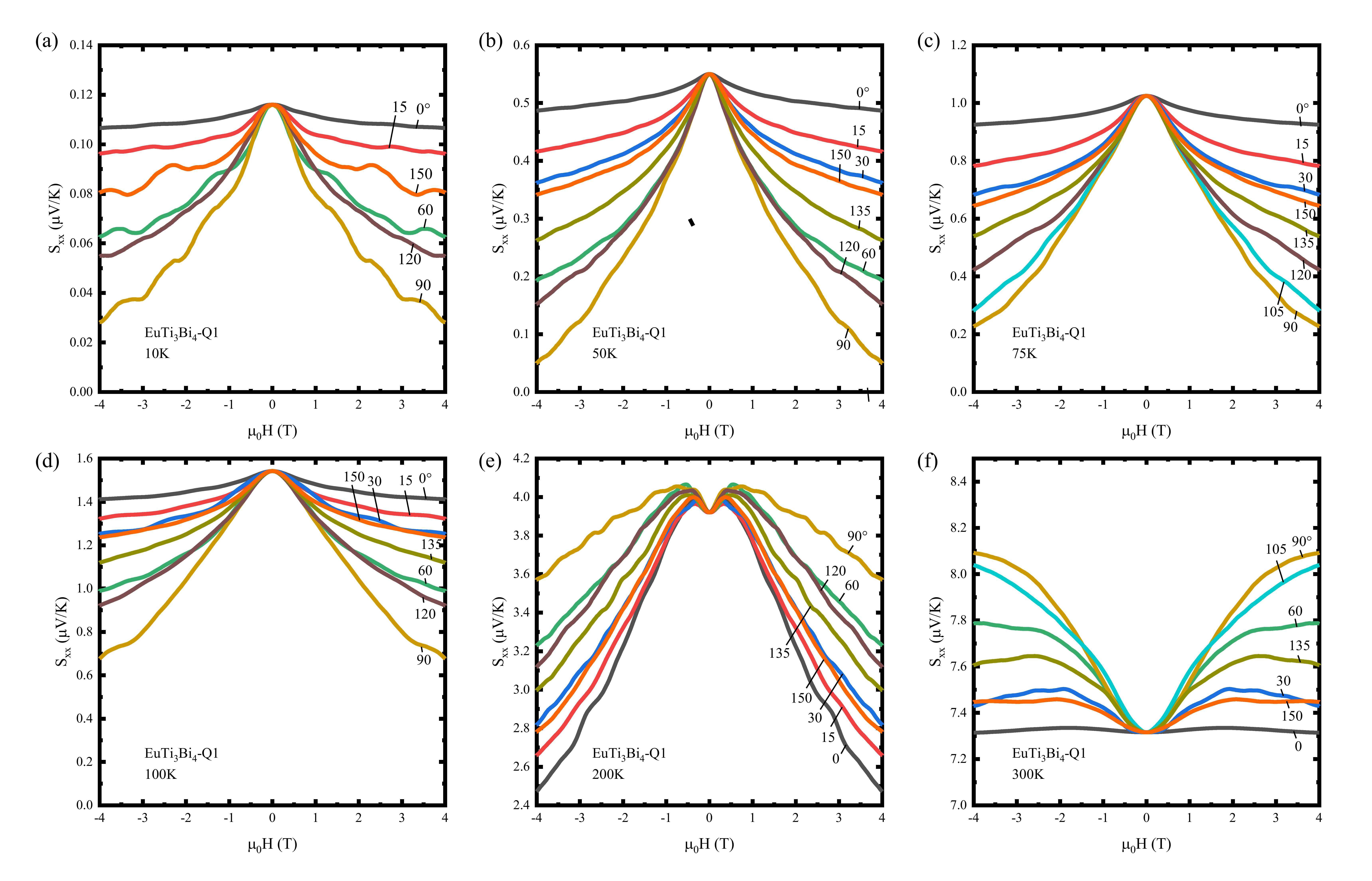}
  \caption{\textbf{Magnetic-field and angular dependence of the
  longitudinal Seebeck coefficient in EuTi$_3$Bi$_4$-Q1.}
  (a--f) Longitudinal Seebeck coefficient $S_{xx}$ as a function of
  magnetic field at 10, 50, 75, 100, 200, and 300~K, respectively,
  for the rotation angles $\theta$ indicated beside the curves.
  At low temperatures, $S_{xx}$ exhibits a pronounced peak near zero
  field and decreases as the magnitude of the field increases. The
  field-induced change is strongest when the field approaches the
  out-of-plane direction. With increasing temperature, the sharp
  low-temperature peak evolves into a broader field dependence.
  At 300~K, the curves near the out-of-plane configuration instead
  show a minimum near zero field and increase with $|\mu_0H|$.
  The angle is measured from the sample plane, so that
  $\theta=0^\circ$ and $90^\circ$ denote in-plane and out-of-plane
  fields, respectively.}
  \label{fig:S2}
\end{figure}

\begin{figure}[htbp]
  \centering
  \includegraphics[width=\linewidth]{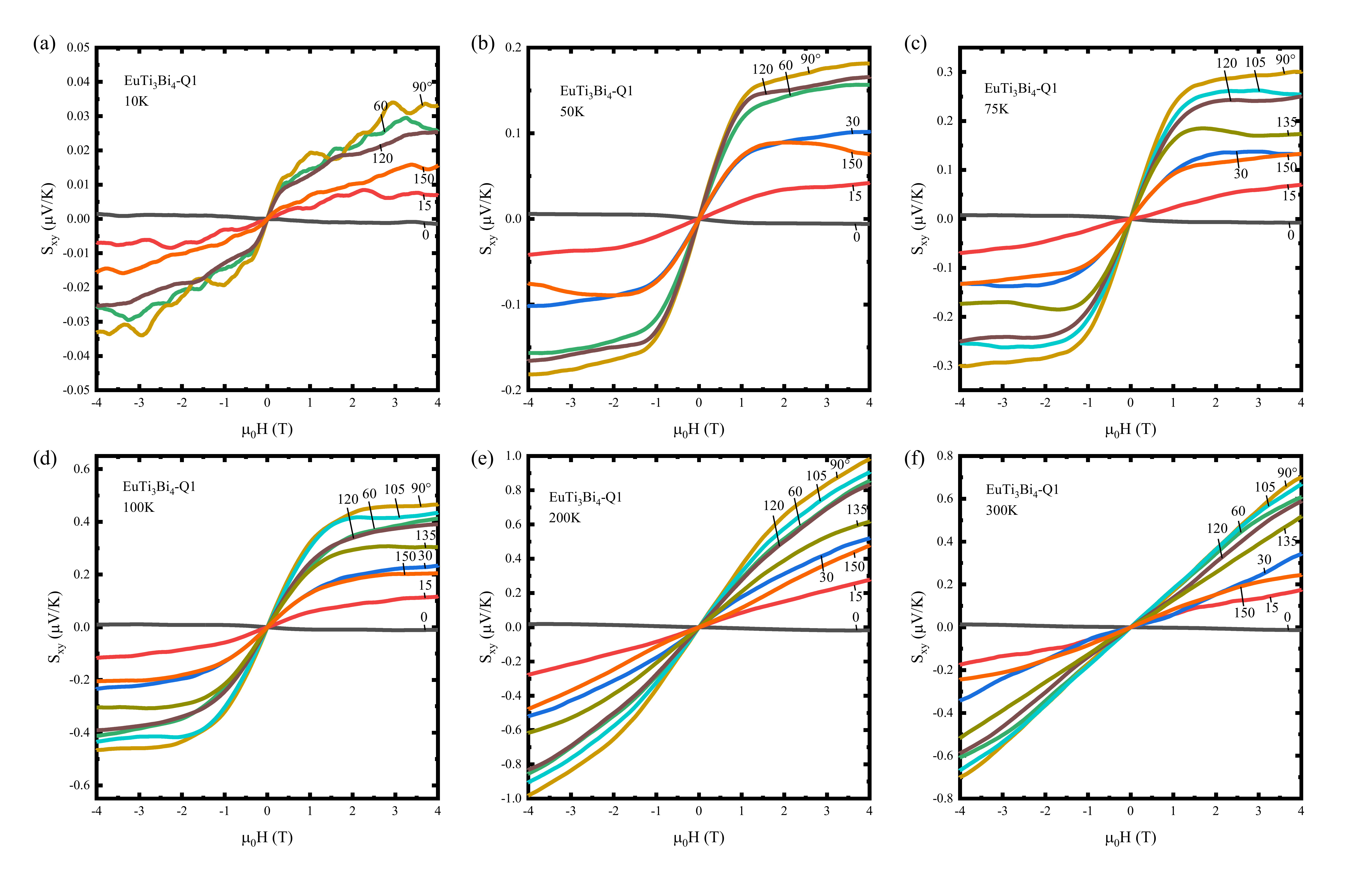}
  \caption{\textbf{Magnetic-field and angular dependence of the
  transverse thermoelectric signal in EuTi$_3$Bi$_4$-Q1.}
  (a--f) Transverse thermoelectric signal $S_{xy}$ as a function of
  magnetic field at 10, 50, 75, 100, 200, and 300~K, respectively,
  for the rotation angles $\theta$ indicated beside the curves.
  The response is small for an in-plane magnetic field
  ($\theta=0^\circ$) and becomes substantially larger as the field
  is rotated toward the out-of-plane direction
  ($\theta=90^\circ$). At lower temperatures, the out-of-plane
  curves exhibit a strongly nonlinear, odd-in-field response,
  including a rapid variation around zero field. The field
  dependence becomes broader at higher temperatures and is closer
  to linear over the measured field range at 200 and 300~K.
  The angle convention is the same as in Fig.~\ref{fig:S2}.}
  \label{fig:S3}
\end{figure}

\begin{figure}[htbp]
  \centering
  \includegraphics[width=\linewidth]{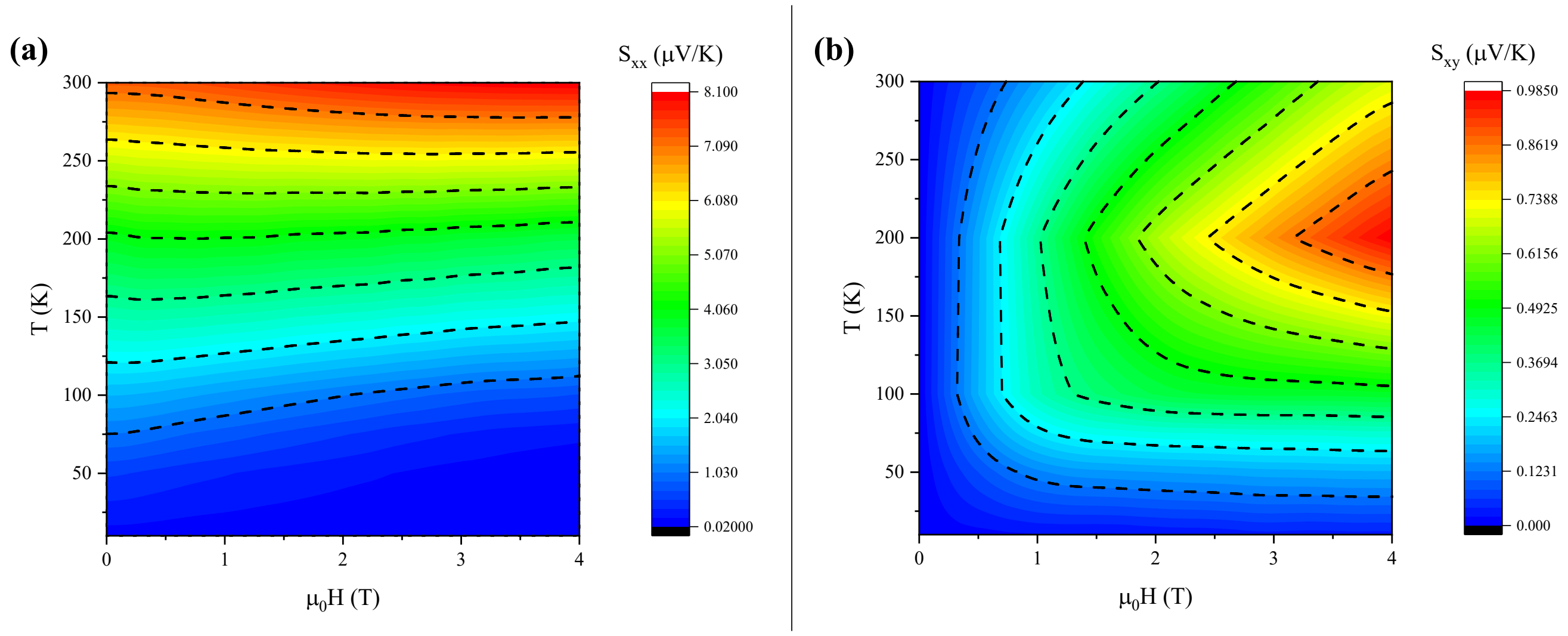}
  \caption{\textbf{Temperature--magnetic-field maps of the
  thermoelectric response in EuTi$_3$Bi$_4$-Q1.}
  (a) Contour map of the longitudinal Seebeck coefficient $S_{xx}$
  as a function of temperature and positive magnetic field.
  $S_{xx}$ increases predominantly with temperature, while its
  field dependence also changes across the measured temperature
  range. (b) Corresponding contour map of the transverse
  thermoelectric signal $S_{xy}$. The transverse response increases
  with field and shows a broad enhancement around the intermediate
  and higher temperatures, with its largest values in the displayed
  field range occurring near 200~K. The color bars give the values
  of $S_{xx}$ and $S_{xy}$, respectively; dashed lines denote
  constant-response contours.}
  \label{fig:S4}
\end{figure}

The field-dependent $S_{xx}$ and $S_{xy}$ curves of
EuTi$_3$Bi$_4$-Q1 are shown at individual temperatures in
Figs.~\ref{fig:S2} and \ref{fig:S3}. Their temperature--field
evolution is summarized in Fig.~\ref{fig:S4}. Throughout these
figures, $\theta=0^\circ$ corresponds to an in-plane magnetic field,
whereas $\theta=90^\circ$ corresponds to an out-of-plane field.

\clearpage

\section{Verification of the linear thermoelectric response in sample Q2}

\begin{figure}[htbp]
  \centering
  \includegraphics[width=\linewidth]{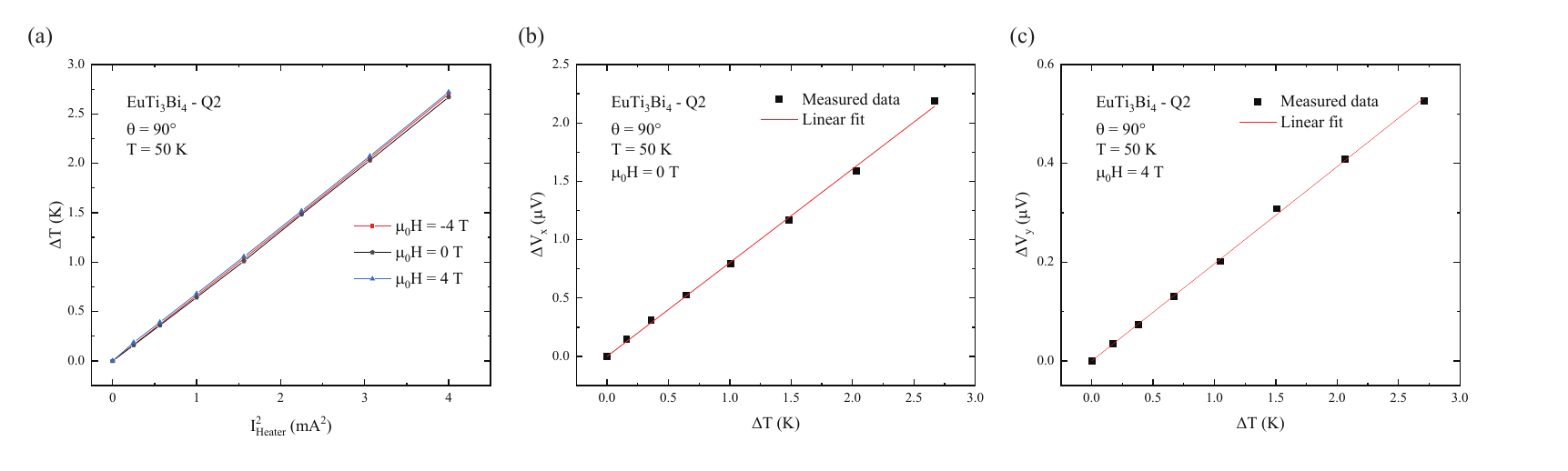}
  \caption{\textbf{Heater-current dependence and verification of
  thermoelectric-voltage linearity in EuTi$_3$Bi$_4$-Q2.}
  Measurements were performed at 50~K with $\theta=90^\circ$,
  corresponding to the out-of-plane magnetic-field configuration.
  (a) Temperature difference $\Delta T$ as a function of the
  squared heater current $I_{\mathrm{Heater}}^2$ at
  $\mu_0H=-4$, 0, and 4~T. The approximately proportional
  dependence shows that the applied heater current produces a
  controlled temperature difference over the plotted range.
  (b) Heater-induced longitudinal voltage change $\Delta V_x$
  versus $\Delta T$ at zero field.
  (c) Heater-induced transverse voltage change $\Delta V_y$
  versus $\Delta T$ at $\mu_0H=4$~T.
  In (b) and (c), squares represent the measured voltage changes
  and red lines represent linear fits. Both voltage changes scale
  approximately linearly with the temperature difference under
  the specified measurement conditions.}
  \label{fig:S5}
\end{figure}

To examine the response to the applied thermal gradient, we varied
the heater current at fixed sample temperature and magnetic field.
Figure~\ref{fig:S5} compares the resulting temperature difference
and thermoelectric voltage changes. The approximately linear
dependencies show that the voltage signals scale with the imposed
temperature difference over the measured range.

\end{document}